\pdfoutput=1
\documentclass[prd,twocolumn,superscriptaddress,nofootinbib,floatfix]{revtex4-2}
\usepackage{amsmath,amssymb,graphicx,bm,xcolor}
\usepackage[colorlinks=true,linkcolor=blue,citecolor=blue,urlcolor=blue]{hyperref}

\newcommand{\Lb}{\bar\Lambda}
\newcommand{\as}{\alpha_s}
\newcommand{\DLL}{D_{\mathrm{LL}}}

\begin{document}

\title{Longitudinal spin transfer $\DLL$ in \texorpdfstring{$\vec p\,p\to\vec\Lambda X$}{polarized pp to polarized Lambda X} at next-to-leading order in QCD}

\author{Barbara J\"ager}
\affiliation{Institute for Theoretical Physics, University of T\"ubingen, Auf der Morgenstelle 14, 72076 T\"ubingen, Germany}
\author{Zhong-Bo Kang}
\affiliation{Department of Physics and Astronomy, University of California, Los Angeles, CA 90095, USA}
\affiliation{Mani L. Bhaumik Institute for Theoretical Physics, University of California, Los Angeles, CA 90095, USA}
\affiliation{Center for Frontiers in Nuclear Science, Stony Brook University, Stony Brook, NY 11794, USA}
\author{Marco Stratmann}
\affiliation{Institute for Theoretical Physics, University of T\"ubingen, Auf der Morgenstelle 14, 72076 T\"ubingen, Germany}
\author{Werner Vogelsang}
\affiliation{Institute for Theoretical Physics, University of T\"ubingen, Auf der Morgenstelle 14, 72076 T\"ubingen, Germany}
\author{Fabian Wunder}
\affiliation{Institute for Theoretical Physics, University of T\"ubingen, Auf der Morgenstelle 14, 72076 T\"ubingen, Germany}
\author{Congyue Zhang}
\affiliation{Department of Physics and Astronomy, University of California, Los Angeles, CA 90095, USA}
\affiliation{Mani L. Bhaumik Institute for Theoretical Physics, University of California, Los Angeles, CA 90095, USA}

\date{December 3, 2026}

\begin{abstract}
We present the next-to-leading order (NLO) QCD corrections for the transfer of longitudinal polarization in partonic scattering, $\vec a\,b\to\vec c\,X$, which we have obtained in three ways:
  by a traditional analytical calculation, with the agentic FeynFacet framework, and by crossing from double-longitudinally polarized scattering. We obtain identical
  results for the three methods. Our phenomenological studies show that for
 the spin transfer $\DLL$ to $\Lambda$ hyperons in polarized proton-proton collisions at RHIC the NLO corrections
 lower $|\DLL|$ by up to 35\%.
We also find that a reliable extraction of the polarized $\Lambda$ fragmentation functions requires a stable baseline for the strange-quark helicity distribution
$\Delta s$ and especially the unpolarized $\Lambda$ fragmentation functions. We discuss the opportunities offered by a joint analysis of the current STAR $\DLL$ data at $\sqrt{s}=200$~GeV and forthcoming data at $\sqrt{s}=510$~GeV, as well as the potential of measurements at forward rapidities.%
\end{abstract}

\maketitle
\section{Introduction}
The $\Lambda$ hyperon is a unique tool for studying how the spin of a parton is transferred to a hadron in fragmentation, since it reveals its polarization through the angular distribution of its weak decay $\Lambda\to p\pi^-$~\cite{ParticleDataGroup:2024cfk}.
Hence, it has a long pedigree in spin physics.
In the naive quark model the $\Lambda$ spin is carried entirely by the strange quark.
Like for nucleons, QCD may break this expectation and allow the $u$ and $d$ quarks to carry a sizable polarization as well~\cite{Burkardt:1993zh,Jaffe:1996wp}.

The transfer of longitudinal polarization to a $\Lambda$ may for example be studied in collisions of a polarized proton with an unpolarized proton,
$\vec{p}p\to \vec{\Lambda}X$. The experimental observable is
\begin{equation}
\DLL=\frac{d\sigma^{++}-d\sigma^{+-}}{d\sigma^{++}+d\sigma^{+-}}
\equiv\frac{d\Delta\sigma}{d\sigma}\,,
\label{eq:dll}
\end{equation}
where the superscripts denote the helicities of the polarized proton and of the $\Lambda$. If the $\Lambda$ is produced at large transverse momentum the
cross sections $d\sigma^{++},d\sigma^{+-}$ may be analyzed in terms of a collinear factorization framework.
Here, the spin transfer described by the numerator of~(\ref{eq:dll}) is decomposed into the helicity parton distributions $\Delta f_a$ for parton $a$ in the polarized proton,
the unpolarized distributions $f_b$ in the other, perturbative hard-scattering cross sections for the partonic reactions $\vec a\,b\to\vec c\,X_{\mathrm{part}}$
($X_{\mathrm{part}}$ denoting an unresolved partonic final state),
and the non-perturbative polarized fragmentation functions $\Delta D_c^\Lambda$ for parton $c$ giving rise to the observed polarized $\Lambda$.
Therefore, polarized $\Lambda$ production may teach us not only about the spin structure of the $\Lambda$, but also about the helicity distributions of the proton, in particular those of strange quarks~\cite{Lu:1995np,Ellis:1995fc,Jaffe:1996wp,Kotzinian:1997vd,deFlorian:1997zj}. In the present paper, we present the NLO QCD corrections for the partonic
cross sections for the spin-transfer reactions $\vec a\,b\to\vec c\,X_{\mathrm{part}}$.

The longitudinal polarization of
$\Lambda$ hyperons has been measured in $e^+e^-$ annihilation at the $Z$ pole~\cite{ALEPH:1996oew,OPAL:1997oem}.
These data were the basis of the NLO analysis of polarized $\Lambda$ fragmentation functions in Ref.~\cite{deFlorian:1997zj} (DSV), which showed that
they do not pin down the flavor structure of the polarized $\Lambda$ fragmentation functions.
Scenarios ranging from polarization carried by strange quarks only to equal polarization of all light flavors describe the data equally well.
Longitudinal spin transfer to a $\Lambda$ has also been measured in semi-inclusive deep-inelastic
scattering~\cite{E665:1999fso,HERMES:2006lro,COMPASS:2009nhs,NOMAD:2000wdf,CLAS:2025jxb}. At the energies of these fixed-target experiments,
however, it is difficult to cleanly separate current and target fragmentation contributions~\cite{Boglione:2016bph,Zhao:2024usu}.

This spin transfer observable $\DLL$ in $\vec{p}p$ scattering was proposed as a probe of $\Delta D_c^\Lambda$ in Ref.~\cite{deFlorian:1998ba}
and measured by the STAR Collaboration at RHIC at $\sqrt{s}=200$~GeV with increasing precision~\cite{STAR:2009hex,STAR:2018pps,STAR:2023hwu}, most recently up to
$\Lambda$ transverse momentum $p_T=8$~GeV. At high $p_T$ the polarized proton is probed at larger momentum fractions $x$, where its polarization is carried mostly by
valence quarks, so that $\DLL$ becomes sensitive to the polarization transfer from $u$ and $d$ quarks to the $\Lambda$, which the $e^+e^-$ data leave unconstrained.
Compared with predictions based on the DSV fragmentation functions, the data were found to disfavor the scenario with equal polarization of all light quarks~\cite{STAR:2023hwu}.

All theoretical studies of the inclusive $\DLL$ so far are at leading order (LO)~\cite{deFlorian:1998ba,Boros:2000ex,Ma:2001na,Xu:2002hz,Xu:2004es,Xu:2005ru,Chen:2007tm,Zhou:2010vm,Du:2017nzy,Liu:2019xcf},
based on the LO partonic cross sections of~\cite{Stratmann:1992gu}.
The NLO corrections for single-inclusive hadron production are known for unpolarized~\cite{Aversa:1988vb}, double-longitudinally polarized~\cite{Jager:2002xm,deFlorian:2002az}, and double-transversely polarized~\cite{Mukherjee:2005rw} collisions, and very recently for the transverse spin transfer~\cite{Kang:2026trt}, but not for the longitudinal spin transfer.
In the present paper we
fill this gap and present the full NLO results for the latter case. We have computed the corrections in three ways: by explicit calculation using the techniques of~\cite{Jager:2002xm},
using the agentic FeynFacet framework~\cite{Kang:2026trt}, and by crossing from the NLO cross sections for double-longitudinally polarized scattering of two {\it incoming} partons $\vec{a}\vec{b}\to cX$.
The
results for the
three calculations agree, and we use them for an NLO analysis of the available RHIC data for $\DLL$, exploring the
roles of the proton's strangeness helicity distribution
$\Delta s$ and the unpolarized $\Lambda$ fragmentation functions.

Section~\ref{sec:partonic} sets up the framework for our calculations by describing kinematics and the general structure of the
NLO results. In Sec.~\ref{sec:calc} we provide details of the three different ways we use to carry out the NLO calculation.
Section~\ref{sec:Pheno} is devoted to the numerical study of $\DLL$ at RHIC, and we summarize our work in Sec.~\ref{sec:conc}.

\section{Partonic cross sections}
\label{sec:partonic}

We consider the reaction $\vec p(P_A)+p(P_B)\to\vec\Lambda(P)+X$, with the $\Lambda$ at
transverse momentum $p_T$ and center-of-mass-frame pseudorapidity $\eta$, counted positive in the direction of the polarized proton.
At high $p_T$ the polarized cross section factorizes into the helicity parton
distributions $\Delta f_a$ of the polarized proton, the unpolarized distributions $f_b$, the polarized fragmentation functions $\Delta D_c^\Lambda$~\cite{deFlorian:1997zj}, and the cross sections for the partonic reactions $\vec a+b\to\vec c+X_{\mathrm{part}}$, which are summed over all partonic final states $X_{\mathrm{part}}$ and integrated over their phase space.
Neglecting all hadronic and partonic masses, one has (cf. Ref.~\cite{Jager:2002xm})
\begin{align}
E\,\frac{d^3\Delta\sigma}{dP^3}=&\frac{1}{\pi S}\sum_{a,b,c}\int_{z_0}^1\frac{dz}{z^2}\int_{VW/z}^{1-(1-V)/z}\frac{dv}{v(1-v)}\nonumber\\
&\times\int_{VW/vz}^1\frac{dw}{w}\,\Delta f_a(x_a,\mu_F)\,f_b(x_b,\mu_F)\nonumber\\
&\times\Delta D_c^\Lambda(z,\mu_F')\,\frac{d\Delta\hat\sigma_{ab}^c}{dv\,dw}\,,
\label{eq:fact}
\end{align}
with $z_0=1-V+VW$, where $\mu_F$ and $\mu_F'$ denote the factorization scales for the initial-state parton distributions and for the fragmentation functions, respectively. The renormalization scale $\mu_R$ enters through the strong coupling in the partonic cross sections, see Eq.~(\ref{eq:partonic}) below.
The hadronic variables are
\begin{equation}
S=(P_A+P_B)^2\,,\quad V=1+\frac{T}{S}\,,\quad W=\frac{-U}{S+T}\,,
\end{equation}
with $T=(P_A-P)^2$ and $U=(P_B-P)^2$, so that $V=1-(p_T/\sqrt S)\,e^{-\eta}$ and $VW=(p_T/\sqrt S)\,e^{\eta}$. The partons have momenta $p_a=x_aP_A$, $p_b=x_bP_B$, and $p_c=P/z$, and the partonic variables are
\begin{equation}
s=(p_a+p_b)^2\,,\quad v=1+\frac{t}{s}\,,\quad w=\frac{-u}{s+t}\,,
\label{eq:vw}
\end{equation}
with $t=(p_a-p_c)^2$ and $u=(p_b-p_c)^2$. From $s=x_ax_bS$, $t=x_aT/z$, and $u=x_bU/z$ follow
\begin{equation}
x_a=\frac{VW}{vwz}\,,\qquad x_b=\frac{1-V}{(1-v)z}\,,
\label{eq:xaxb}
\end{equation}
and
\begin{equation}
s=\frac{VW(1-V)}{vw(1-v)z^2}\,S\,.
\label{eq:s}
\end{equation}
The limits in Eq.~(\ref{eq:fact}) follow from $x_a\le1$ and $x_b\le1$.

The partonic cross section difference
\begin{equation}
	d\Delta\hat\sigma_{ab}^c=d\hat\sigma_{ab}^c(+,+)-d\hat\sigma_{ab}^c(+,-)
\end{equation}
is computed for the reaction $\vec a+b\to\vec c+X_{\mathrm{part}}$, the entries $(+,\pm)$ indicating
the helicities of partons $a$ and $c$, respectively. The unpolarized cross section in the denominator of Eq.~(\ref{eq:dll}) has the same form, with the corresponding
unpolarized quantities $f_a$, $D_c^\Lambda$, and $d\hat\sigma_{ab}^c$ replacing their polarized counterparts.

At LO, $X_{\mathrm{part}}$ consists of a single parton, so that $s+t+u=0$ and thus $w=1$.
At NLO, $2\to3$ reactions contribute, and $X_{\mathrm{part}}$ has the invariant mass squared $s+t+u=sv(1-w)$.
The partonic cross section of each channel then has a general form akin to the one given in~\cite{Jager:2002xm}
for the case of scattering of two longitudinally polarized incoming partons:
\begin{align}
s\,\frac{d\Delta\hat\sigma_{ab}^c}{dv\,dw}=\;&s\,\frac{d\Delta\hat\sigma_{ab}^{c,\rm Born}}{dv}\,\delta(1-w)
+\as^3\bigg[\frac{c_{\rm reg}(v,w)}{w} \nonumber\\
&+c_{0}(v)\Big[\frac{1}{1-w}\Big]_+ + c_{1}(v)\Big[\frac{\ln(1-w)}{1-w}\Big]_+ \nonumber\\
&+ c_\delta(v)\,\delta(1-w)\bigg],
\label{eq:partonic}
\end{align}
with $\as=\as(\mu_R)$ and the plus distributions defined by $\int_0^1dw\,f(w)\,[g(w)]_+=\int_0^1dw\,[f(w)-f(1)]\,g(w)$.
The coefficients depend in addition on the scale logarithms
$\ln(\mu_R^2/s)$, $\ln(\mu_F^2/s)$, and $\ln(\mu_F'^2/s)$.
For the channels without a Born term only $c_{\rm reg}$ is present.
We note that the Born cross sections are of order $\as^2$.

The partonic channels fall into the 16 classes of~\cite{Aversa:1988vb,Jager:2002xm}, from $qq'\to qX_{\mathrm{part}}$ to $gg\to qX_{\mathrm{part}}$.
Since for a given class the polarized initial parton can be either of the two incoming partons (for example the quark or the gluon in $qg\to qX_{\mathrm{part}}$),
two cross sections are needed for each class. Six classes, such as $qg\to\bar q'X_{\mathrm{part}}$, have no Born term and thus first arise at NLO.

\section{Calculation}
\label{sec:calc}

\subsection{Traditional analytical calculation}
\label{sec:calcA1}

We have computed the cross sections $d\Delta\hat\sigma_{ab}^c$ for the various partonic processes $\vec{a}b\to\vec{c}+X_{\mathrm{part}}$
at NLO by extending the techniques
described in Ref.~\cite{Jager:2002xm} for the case of two incoming longitudinally polarized
partons and unpolarized final-state partons. We use helicity projection operators
for the fragmenting final-state parton and sum instead over polarizations of one of the incoming ones.
The calculation is performed in dimensional regularization, in $d=4-2\varepsilon$ dimensions, with the $\overline{\rm MS}$ scheme.
To treat $\gamma_5$ and the Levi-Civita tensor needed for projecting on definite helicities,
we follow~\cite{Jager:2002xm} to use the HVBM prescription~\cite{tHooft:1972tcz,Breitenlohner:1977hr}.

As usual, we compute the $2\to 3$ real-emission contributions and integrate them over
the phase space of the unobserved partons given in~\cite{Jager:2002xm}. The result is combined with the virtual
corrections, which we obtain from the one-loop helicity amplitudes presented in~\cite{Kunszt:1993sd}.
Finally, in order to obtain the finite helicity transfer coefficients $c_{\rm reg}$, $c_0$,
$c_1$, and $c_\delta$ in Eq.~(\ref{eq:partonic}),
we subtract the collinear divergences.
The corresponding factorization ``counter'' terms are assembled from the Born hard parts and the
splitting kernels for the chosen polarization assignment.  The
collinear limits associated with $a$ and $c$ involve polarized kernels,
whereas those associated with $b$ involve unpolarized ones.  We retain
separate scales $\mu_F$ and $\mu'_F$ for the incoming and fragmenting
partons, respectively.
As discussed in Refs.~\cite{Vogelsang:1995vh,Vogelsang:1996im,Mertig:1995ny,Moch:2015usa}, a finite renormalization,
$-(\as/2\pi)\,4C_F(1-z)$ convoluted with the Born cross section, restores helicity conservation
at the quark-gluon vertex.
This is needed here both for the polarized incoming quark and for a polarized fragmenting quark~\cite{Stratmann:1996hn,deFlorian:1996ki}.
The results then match the standard $\overline{\rm MS}$ helicity distributions and the polarized fragmentation functions of~\cite{deFlorian:1997zj}.

\subsection{Calculation with FeynFacet}
\label{sec:calcA2}

FeynFacet~\cite{Kang:2026trt} organizes the analytic NLO calculation of a single-inclusive cross section into a sequence of Mathematica programs, which AI agents develop and run with the observables and conventions specified by physicists.
Diagrams are generated with FeynArts~\cite{Hahn:2000kx} and evaluated with FeynCalc~\cite{Shtabovenko:2023idz,Shtabovenko:2025lxq}, and, as a cross-check,
independently with both FORM~\cite{Ruijl:2017dtg,Davies:2026cci} and Tracer~\cite{Jamin:1991dp}.
The $2\to3$ phase-space integrals are treated as cut loop integrals~\cite{Anastasiou:2002yz}, reduced with Kira~\cite{Klappert:2020nbg,Lange:2025fba}, and the master integrals are evaluated with SubTropica~\cite{Giroux:2026tgd}.
The framework contains the unpolarized and double-longitudinally polarized cross sections for all 16 classes, computed within FeynFacet and checked numerically against the codes of~\cite{Aversa:1988vb,Jager:2002xm}.
The helicity transfer differs from these only in the spin projections of the squared amplitudes and in the counterterms.
Our calculation therefore uses the same programs for the generation of the diagrams, the reduction to master integrals, and their evaluation.
All steps are run anew for the helicity transfer with three ingredients added: the projection onto the helicity of the
``observed'' outgoing
parton, the collinear counterterms for the polarized fragmenting parton, and the finite HVBM term for a polarized fragmenting quark.
To verify the correct implementation of these new ingredients before applying them to hadronic collisions, we checked them in the simpler case of lepton-nucleon scattering with the lepton unobserved~\cite{Hinderer:2015hra,Hinderer:2017ntk}. There, helicity conservation requires that the transfer cross section from a
target quark in $\ell \vec{q}\to\vec q X_{\mathrm{part}}$ is equal to the unpolarized cross section, and the transfer cross section from the lepton in $\vec{\ell} q\to\vec q X_{\mathrm{part}}$ is equal to the double-longitudinal one.
Both relations hold exactly upon inclusion of the finite HVBM counterterm for the fragmenting quark.

The computing effort is modest.
On a standard desktop computer (Intel i5-4590, 16~GB memory), a complete run of the partonic calculation for all 16 classes, from the generation of the diagrams to the final coefficients, takes 7.3~hours, with one Mathematica kernel that distributes the squared matrix elements over three parallel subkernels, and needs less than 8~GB of memory.
Two thirds of this time is spent on the squared matrix elements, 0.8~hours on the reduction and the master integrals, and 1.8~hours on the assembly of the coefficients. The largest class, $gg\to gX_{\mathrm{part}}$, takes 1.9~hours.
The whole calculation, from the first test on lepton-nucleon scattering to coefficients that pass the checks of Sec.~\ref{sec:checks}
below, took about twelve hours of wall-clock time.
FeynFacet was run by Claude Opus 5.5 using about 80 million input tokens (of which about 99\% were reads from the prompt cache) and 0.3 million output tokens across 375 calls.

Consistency checks of the FeynFacet calculation
include complete pole cancellation, a scale dependence consistent with the evolution of the distributions and the running coupling, and agreement of the squared matrix elements obtained with FeynCalc, FORM, and Tracer via the alternative routes offered by FeynFacet.
Furthermore, the coefficient $c_1$ of the leading threshold logarithm, relative to the respective Born cross section, equals that of the spin-averaged cross section, since soft gluons do not change helicities.
Additionally, in the classes $qq'\to qX_{\mathrm{part}}$ and $q\bar q'\to qX_{\mathrm{part}}$ the observed quark continues the line of parton $a$, so that the transfer cross section from $a$ ($b$) must equal the unpolarized (double-longitudinal) cross section.
Both identities hold exactly, in comparison with the FeynFacet results for these cross sections, which agree with~\cite{Aversa:1988vb,Jager:2002xm}.

\subsection{Crossing construction of the helicity-transfer hard parts}
\label{sec:calcA}

The NLO terms for $d\Delta\hat\sigma_{ab}^c$ may also be obtained by crossing
of the NLO partonic cross sections for scattering of two incoming longitudinally polarized partons,
$\vec{a}\vec{b}\to c+X_{\mathrm{part}}$ available from~\cite{Jager:2002xm}. Schematically, one relates
\begin{equation}
 \vec a+\vec{\bar c}\to\bar b+X_{\mathrm{part}}
 \quad\longrightarrow\quad
 \vec a+b\to\vec c+X_{\mathrm{part}}',
 \label{eq:spin-transfer-crossing}
\end{equation}
where the bar denotes the charge-conjugate parton, with $\bar g=g$.
The unobserved spins are summed and the
spin of the incoming unpolarized parton is
averaged. In the notation of Eq.~(\ref{eq:vw}), exchanging the incoming leg $b$ with the
observed leg $c$, with the appropriate reversal of momenta, interchanges
$s$ and $t$.  The corresponding substitution then is
\begin{equation}
 v\longrightarrow-\frac{v}{1-v},\qquad w\longrightarrow w.
 \label{eq:initial-final-crossing}
\end{equation}
Depending on the channel, charge conjugation and a preliminary
$t\leftrightarrow u$ exchange are needed to put the polarized legs in
the required positions. This initial exchange acts as
$(v,w)\to(1-vw,(1-v)/(1-vw))$, or $v\to1-v$ at $w=1$.

We apply crossing separately to the dimensionally regulated $2\to3$
contributions and the $2\to2$ one-loop virtual corrections.
Crossing requires some care with
the phase-space convention of the input expressions. Furthermore,
factors of the form $(1-v)^{-\varepsilon}$ arising from phase integration,
which give logarithms when combined with $1/\varepsilon$ poles, need
to be continued to the physical region of the target reaction.  In particular,
under crossing,
\begin{equation}
 \ln(1-v)\longrightarrow-\ln(1-v),\qquad
 \ln v\longrightarrow\ln v-\ln(1-v)-i\pi.
 \label{eq:crossing-logs}
\end{equation}
Spin and color normalization factors need to be modified separately for each channel.
The helicity of the crossed polarized parton is reversed, and each crossed fermion gives a factor $-1$. If the unpolarized incoming parton $b$ is a gluon, its spin average becomes $1/[2(1-\varepsilon)]$. Combined with the poles, this produces finite terms.

Finally, the crossed real and virtual contributions are combined with
the factorization subtraction terms, which we set up from scratch, without
referring to crossing. As a test of the crossing
procedure, we also applied it to the unpolarized case, which provides consistency relations
among the various partonic channels that we found to be satisfied.

\subsection{Comparison of calculations}\label{sec:checks}

For all channels, the perturbative coefficients $c_{\rm reg}$, $c_0$,
$c_1$, and $c_\delta$ in Eq.~(\ref{eq:partonic}) from the traditional calculation (Sec.~\ref{sec:calcA1}) agree with those from FeynFacet (Sec.~\ref{sec:calcA2}) and from crossing (Sec.~\ref{sec:calcA}).
We have also compared two independent hadron-level codes, one based on the FeynFacet coefficients and one on those from crossing.
Run with identical parton distributions and fragmentation functions, they give the same polarized
cross section to a relative accuracy of $2\times10^{-4}$ for kinematics of interest at RHIC (see next section), which is within the uncertainty
of the Monte Carlo integration.

The coefficients $c_{\rm reg}$, $c_0$, $c_1$, and $c_\delta$ for all channels are provided as ancillary files in the format of the FeynFacet coefficient tables~\cite{Kang:2026trt}.

\section{Phenomenology}
\label{sec:Pheno}

\subsection{Inputs}\label{sec:inputs}

We compute $\DLL$ for the sum of $\Lambda$ and $\Lb$ production, $\vec p\,p\to(\vec\Lambda+\vec{\Lb})X$, at $\sqrt{s}=200$~GeV. Cross sections are
integrated over $0<\eta<1.2$ or $-1.2<\eta<0$ as in the STAR analysis~\cite{STAR:2023hwu}. For the polarized fragmentation functions we use the three DSV scenarios~\cite{deFlorian:1997zj}.
They are defined at a low input scale by the polarization of the $s$ quark and by the relative polarization $N_u$ of
the $u$ and $d$ quarks (Table~\ref{tab:scen}), and are then evolved. To date, these are the only polarized $\Lambda$ fragmentation functions available at NLO.

\begin{table}[tb]
\caption{The DSV scenarios~\cite{deFlorian:1997zj}: polarized $\Lambda$ fragmentation functions at the input scale $\mu_0^2=0.34$~GeV$^2$ (NLO), $\Delta D_s^\Lambda=z^\alpha D_s^\Lambda$
(where $D_s^\Lambda$ is the unpolarized $s\to\Lambda$ fragmentation function) and $\Delta D_u^\Lambda=\Delta D_d^\Lambda=N_u\,\Delta D_s^\Lambda$, with $\Delta D_g^\Lambda$ and the antiquark fragmentation set to zero. The parameter $\alpha$ is fitted to the LEP data. Scenario~1 corresponds to the naive quark model.}
\label{tab:scen}
\begin{ruledtabular}
\begin{tabular}{lccc}
 & scenario~1 & scenario~2 & scenario~3\\
\hline
$N_u$ & 0 & $-0.2$ & 1\\
$\alpha$ & 0.44 & 0.13 & 1.33\\
polarized at $\mu_0$ & $s$ only & $s$; $u$, $d$ opposite & $u$, $d$, $s$
equal\\
\end{tabular}
\end{ruledtabular}
\end{table}

The polarized gluon fragmentation function is unknown. In the DSV sets it is assumed to vanish at the input scale so that it is generated purely
by evolution. At the scales relevant for the RHIC data, $\Delta D_g^\Lambda/D_g^\Lambda$ remains below about 0.1 in scenarios~1 and~2 and below 0.25 in scenario~3.
We keep it in this form and further discuss its role in Sec.~\ref{sec:results}.

The unpolarized DSV set assumes that $u$, $d$, and $s$ quarks fragment equally into $\Lambda$ hyperons. The recent MAPFF1.0 analysis of $e^+e^-$ and SIDIS data~\cite{Bertone:2026fnm} instead finds the fragmentation of $u$ and $d$ quarks suppressed by an order of magnitude. As an alternative we therefore use MAPFF1.0, in its version with all distributions required to be positive, multiplied by the DSV ratios $\Delta D/D$ for each flavor at the same scale. Such sets are models of the flavor dependence, not fits, and satisfy the polarized evolution equations only approximately. As a second alternative we use AKK08~\cite{Albino:2008fy} in the same way. Besides $e^+e^-$ data, its fit includes the $\Lambda$ spectra measured in $pp$ and $p\bar p$ collisions at RHIC and the Tevatron. Finally, we use in the same way the recent NPC23 fit~\cite{Gao:2025bko} to $e^+e^-$, SIDIS, and LHC data.
The NPC23 fit uses an input scale of 5~GeV and $pp$ data only for $p_T>4$~GeV. Its grids start at 4~GeV, so we adopt them at that scale for $p_T<2$~GeV. Of the STAR data points this affects only the lowest one, and omitting it does not change our conclusions for NPC23.

\begin{figure}[tb]
\includegraphics[width=\columnwidth]{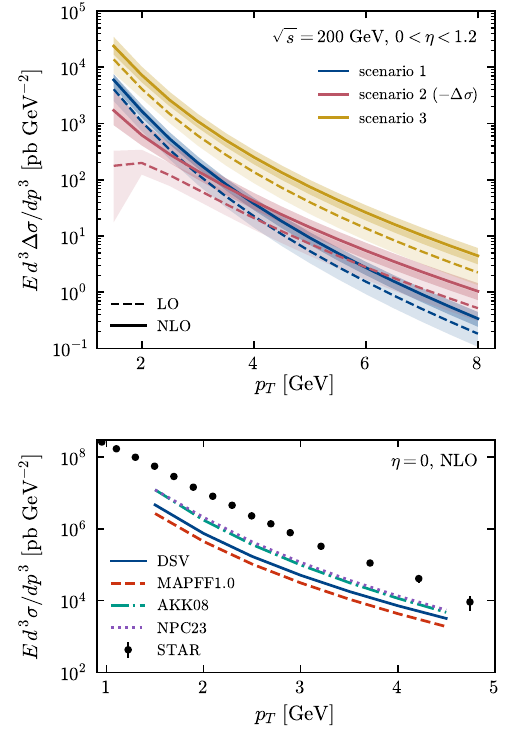}
\caption{Upper panel: polarized cross section for $\vec p\,p\to(\vec\Lambda+\vec{\Lb})X$ at $\sqrt{s}=200$~GeV, averaged over $0<\eta<1.2$, with DSSV14 helicity PDFs and the DSV fragmentation functions, at LO (dashed) and NLO (solid) for the three scenarios: scenario~1 (blue), scenario~2 (red; shown is $-\Delta\sigma$), and scenario~3 (yellow). Bands: variation of $\mu_R$ and $\mu_F=\mu_F'$ independently by factors of two around $2p_T$. Lower panel: unpolarized cross section for $p\,p\to(\Lambda+\Lb)X$ at $\eta=0$ at NLO with the DSV (blue solid), MAPFF1.0 (red dashed), AKK08 (teal dash-dotted), and NPC23 (purple dotted) fragmentation functions, compared with the STAR data for $\Lambda+\Lb$ at $|y|<0.5$~\cite{STAR:2006nmo} (yields per non-singly-diffractive event times $\sigma_{\rm NSD}=30$~mb).}
\label{fig:nlo}
\end{figure}

For the helicity parton distribution functions
(PDFs) we use DSSV14~\cite{deFlorian:2014yva,DeFlorian:2019xxt} and compare with BDSSV24~\cite{Borsa:2024mss} and NNPDFpol2.0~\cite{Cruz-Martinez:2025ahf}. For the unpolarized PDFs we use CT18~\cite{Hou:2019efy}. With NNPDF4.0~\cite{NNPDF:2021njg} instead, $\DLL$ changes by less than $5\times10^{-4}$.

We use the NLO sets also at LO, so that our LO and NLO predictions differ only in the partonic cross sections. We set $\mu_R=\mu_F=\mu_F'=2p_T$ and vary $\mu_R$ and $\mu_F=\mu_F'$ independently by factors of two, omitting the two opposite variations. Our central scale choice is motivated by the observation that the hard scale of the partonic reaction is set by the transverse momentum of the fragmenting parton, $p_T/z$, rather than by that of the observed hadron~\cite{Braaten:1994xb}. With typical momentum fractions $\langle z\rangle\approx0.4$--0.6 in hadron production at colliders~\cite{Sassot:2010bh,dEnterria:2013sgr}, this suggests scales of about $2p_T$, as used, e.g., in~\cite{Mukherjee:2005rw}. We neglect the $\Lambda$ mass, as was done in the DSV and MAPFF1.0 fits. AKK08 includes hadron-mass effects in its fit~\cite{Albino:2008fy}. A consistent treatment of the $\Lambda$ mass would require refitting the fragmentation functions.

The hadronic cross sections are computed with a Python code that convolves the coefficients of Eq.~(\ref{eq:partonic}) with the parton distributions and fragmentation functions.
The code was written and run by the same AI agent as the FeynFacet calculation (Claude Opus 5.5), with the inputs and observables specified by us.
As mentioned in Sec.~\ref{sec:checks}, with identical inputs it agrees with the Fortran code of the calculation of Sec.~\ref{sec:calcA} to the precision of the numerical integration.
All results and figures of this section are obtained with this code and conventional plotting scripts.

\subsection{Results}\label{sec:results}

\begin{figure*}[t]
\includegraphics[width=0.98\textwidth]{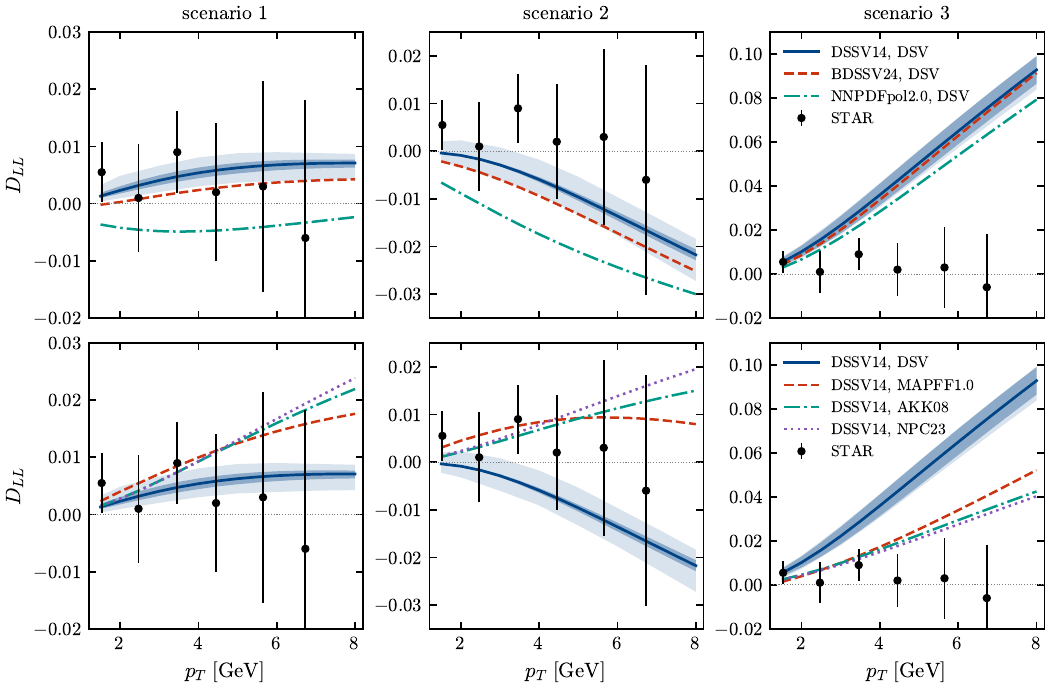}
\caption{$\DLL$ for $\vec p\,p\to(\vec\Lambda+\vec{\Lb})X$ at $\sqrt{s}=200$~GeV and $0<\eta<1.2$ at NLO for the three DSV scenarios, compared with the STAR data~\cite{STAR:2023hwu} (statistical and systematic uncertainties added in quadrature). Blue solid lines: DSSV14 helicity PDFs and the DSV fragmentation functions, with the scale uncertainty (dark band) and with the DSSV14 uncertainty added in quadrature (light band). Around this reference choice one input is varied at a time; Table~\ref{tab:chi2} gives all combinations. Upper row: other helicity distributions, BDSSV24 (red dashed) and NNPDFpol2.0 (teal dash-dotted), with the DSV fragmentation functions. Lower row: other unpolarized fragmentation functions, MAPFF1.0 (red dashed), AKK08 (teal dash-dotted), and NPC23 (purple dotted), with $\Delta D=(\Delta D/D)_{\rm DSV}\,D$ and DSSV14.}
\label{fig:main}
\end{figure*}

The upper panel of Fig.~\ref{fig:nlo} shows the polarized cross sections at LO and NLO, for DSSV14 helicity distributions and the DSV fragmentation functions.
In the following, this will be our reference choice.
The NLO corrections are large, with $K$ factors of 1.5--2.1, but similar to those for the unpolarized cross section, shown in the lower panel, where $K$ factors are 2.1--2.3. They thus cancel to a significant degree
in $\DLL$, which is smaller at NLO than at LO by up to 35\% at low $p_T$, except in scenario~2, where the LO helicity transfer cross section is very small. The scale dependence is reduced at NLO by about a factor of two for the polarized cross sections and by about 1.6 for the unpolarized one. In $\DLL$ it largely cancels, and at NLO it is well below the uncertainties (Fig.~\ref{fig:main}) of the
STAR data~\cite{STAR:2023hwu}.

With all four fragmentation sets the unpolarized NLO cross section at central rapidity lies well below the STAR measurements~\cite{STAR:2006nmo} (lower panel of Fig.~\ref{fig:nlo}), by about an order of magnitude with DSV, a known shortcoming of this set, by even more with MAPFF1.0, and by factors of about four to six with AKK08 and NPC23.\footnote{In its $\DLL$ analysis, STAR estimates that about half of the $\Lambda$ hyperons come from decays of heavier hyperons such as $\Sigma^0$ and $\Xi$ (feed-down)~\cite{STAR:2023hwu}. Like the measurements, the fragmentation functions we use refer to all $\Lambda$ hyperons, including those from decays. Models that treat the decays and their effect on the spin transfer explicitly are discussed in Refs.~\cite{Xu:2002hz,Xu:2005ru,Chen:2007tm}.} This is so even for AKK08, whose fit includes these data. Its authors already noted the discrepancy~\cite{Albino:2008fy}. The present fragmentation functions most compatible with these data, AKK08 and NPC23, thus account for
perhaps just a quarter of the $\Lambda$ hyperons measured at RHIC for $p_T\le4$~GeV.
Higher-twist processes, in which the baryon is produced directly in the hard scattering, have been proposed as an additional source of baryons at RHIC~\cite{Brodsky:2008qp,Arleo:2009ch}.

We note that the choice of $\mu_R=\mu_F=\mu_F'=2p_T$ for our default scale makes this discrepancy particularly
pronounced; for a lower scale a somewhat better -- albeit by no means satisfactory -- agreement would be obtained. Except for DSV, the
various sets also agree in that most of the predicted $\Lambda$ hyperons come from gluons, about 90\% in AKK08 and NPC23.
Clearly, in the light of the discrepancy observed for the unpolarized cross section, general caution is advised when considering $\DLL$. We will
return to this issue below.

Figure~\ref{fig:main} shows our NLO results
for $\DLL$
for various combinations of helicity distributions and $\Lambda$ fragmentation
functions. With DSSV14 helicity PDFs and the DSV fragmentation functions, $\DLL$ rises to about 0.09 at $p_T=8$~GeV in scenario~3, while it stays within about $\pm0.02$ in scenarios~1 and~2. In scenario~3 the other helicity distributions change $\DLL$ by at most 15\%, while
other unpolarized fragmentation functions,
MAPFF1.0, AKK08, and NPC23, reduce it by about a factor of two. In scenarios~1 and~2 the changes are as large as $\DLL$ itself. In scenario~2 even the sign
of $\DLL$ depends on the
unpolarized
fragmentation functions.

Table~\ref{tab:chi2} lists the $\chi^2$ values obtained for our various combinations of input distributions when compared to the six STAR data points at $0<\eta<1.2$~\cite{STAR:2023hwu}, with statistical and systematic uncertainties added in quadrature. At 95\% confidence level, $\chi^2>12.6$ excludes a prediction. Taking into account that the luminosity uncertainty is correlated among the points changes the $\chi^2$
values by less than 20\%. With the DSV fragmentation functions, scenario~3 is excluded at LO and NLO and for all three sets of helicity distributions, in line with the STAR analysis~\cite{STAR:2023hwu}. Scenarios~1 and~2 are compatible with the data for DSSV14 and BDSSV24. At $-1.2<\eta<0$, where $\DLL$ is smaller by a factor of 3 to 5, the data do not discriminate between the scenarios.

We note that STAR measures $\DLL$ for $\Lambda$ hyperons associated with a reconstructed jet of $p_T>5$~GeV~\cite{STAR:2018pps,STAR:2023hwu}, while our predictions are for inclusive $\Lambda$ production. At the lowest $p_T$ this selects $\Lambda$ hyperons that carry a
relatively
small fraction of the jet momentum. STAR includes the bias from its jet triggers, estimated with a simulation, as its largest systematic uncertainty~\cite{STAR:2023hwu}. Although a dedicated phenomenological analysis of $\Lambda$ production
inside jets is beyond the scope of this paper, the NLO hard-scattering
coefficients obtained here can also be used to describe longitudinal
spin transfer to hyperons inside jets by combining them with the
appropriate polarized semi-inclusive fragmenting jet
functions~\cite{Kang:2020xyq,Kang:2023elg}. As a test we omit the data points below 3~GeV (4~GeV). Scenario~3 then remains excluded with the DSV fragmentation functions, with $\chi^2\ge21$ for four (three) points, while the constraint on $\Delta s$ discussed below weakens.

\begin{table}[tb]
\caption{$\chi^2$ for $\Lambda+\Lb$ at $0<\eta<1.2$ with respect to the six STAR data points~\cite{STAR:2023hwu}, central scale, for the helicity distributions $\Delta f$ and the unpolarized fragmentation functions $D$ indicated; the polarized ones are $\Delta D=(\Delta D/D)_{\rm DSV}\,D$ for each flavor. For $\DLL=0$ one finds $\chi^2=2.8$.}
\label{tab:chi2}
\begin{ruledtabular}
\begin{tabular}{lllccc}
order & $\Delta f$ & $D$ & scen.~1 & scen.~2 & scen.~3\\
\hline
LO  & DSSV14      & DSV      & 1.3  & 6.3  & 53.1 \\
NLO & DSSV14      & DSV      & 1.5  & 6.2  & 41.7 \\
NLO & BDSSV24     & DSV      & 2.3  & 10.3 & 37.3 \\
NLO & NNPDFpol2.0 & DSV      & 7.6  & 24.2 & 26.2 \\
NLO & DSSV14      & MAPFF1.0 & 2.3  & 1.3  & 9.7  \\
NLO & BDSSV24     & MAPFF1.0 & 2.7  & 2.6  & 7.7  \\
NLO & NNPDFpol2.0 & MAPFF1.0 & 14.7 & 22.3 & 6.6  \\
NLO & DSSV14      & AKK08    & 2.7  & 2.0  & 7.5  \\
NLO & BDSSV24     & AKK08    & 2.2  & 2.4  & 5.6  \\
NLO & NNPDFpol2.0 & AKK08    & 5.2  & 9.1  & 3.1  \\
NLO & DSSV14      & NPC23    & 2.8  & 2.3  & 6.5  \\
NLO & BDSSV24     & NPC23    & 2.3  & 2.3  & 4.9  \\
NLO & NNPDFpol2.0 & NPC23    & 4.0  & 6.2  & 3.1  \\
\end{tabular}
\end{ruledtabular}
\end{table}

With the other unpolarized fragmentation functions the picture changes. With MAPFF1.0, AKK08, and NPC23, scenario~3 is compatible with the data for all three sets of helicity distributions, and with NNPDFpol2.0 it even describes them best (Table~\ref{tab:chi2}). Scenario~3 differs from scenario~1 through the polarization transferred from $u$ and $d$ quarks, which dominate the polarized proton parton distributions
at large $x$. For these three sets, $u$ and $d$ quarks are much less likely to fragment into $\Lambda$ hyperons than in DSV, so that $\DLL$ in scenario~3 is only about half as large. The negative $\Delta s$ of NNPDFpol2.0 (Sec.~\ref{sec:ds}) lowers $\DLL$ in all scenarios, in scenarios~1 and~2 away from the data and in scenario~3 towards them.

The polarized gluon fragmentation function adds a further uncertainty that becomes important once the unpolarized fragmentation is gluon dominated,
as is the case for AKK08 and NPC23. It is not constrained by the $e^+e^-$ data, and in the DSV scenarios it is not a fitted quantity but is generated by evolution from the quarks. In AKK08 and NPC23, however, about 90\% of the unpolarized $\Lambda$ hyperons come from gluons. Our way of constructing $\Delta D_g^\Lambda=(\Delta D_g/D_g)_{\rm DSV}\,D_g^\Lambda$ then turns this evolution-generated gluon polarization into a large part of $\DLL$, and differences between the scenarios may reflect the assumed gluon spin transfer rather than that of the quarks. We therefore vary $\Delta D_g^\Lambda$ to see how strongly our conclusions depend on it.

In the case of the DSV fragmentation functions
this matters little: setting $\Delta D_g^\Lambda=D_g^\Lambda$ at the input scale changes the predictions only slightly~\cite{deFlorian:1998ba}. The data also limit the gluon polarization. If the $\Lambda$ polarization came only from gluons, with $\Delta D_g^\Lambda=D_g^\Lambda$ at the scale $\mu_F'$, the data would exclude it ($\chi^2=41$). For the gluon-dominated sets the picture is different. If we set
$\Delta D_g^\Lambda$
to zero, with NPC23 and DSSV14, all three scenarios describe the data equally well ($\chi^2\approx2$). If we double it, scenario~3 is excluded ($\chi^2=23$), while scenarios~1 and~2 are not.
In this case, the data would test the spin transfer from gluons rather than the scenarios for the quarks.

Finally, none of the fragmentation functions describes the measured $\Lambda$ yield, and DSV accounts for only about a tenth of it (Fig.~\ref{fig:nlo})
for our default scale choice.
If the missing $\Lambda$ hyperons, a fraction $f$ of the yield, were produced without spin transfer, the measured $\DLL$ would be reduced by $(1-f)$. With DSSV14 and the DSV fragmentation functions, scenario~3 then remains excluded only for $f<0.43$, while the missing fraction of the inclusive yield is about 0.9.

With the present unpolarized fragmentation functions, the STAR data thus exclude scenario~3 only if the fragmentation is of the DSV type, in which $u$, $d$, and $s$ quarks fragment equally into $\Lambda$ hyperons. Whether scenario~3, which the STAR analysis disfavors on the basis of the DSV sets~\cite{STAR:2023hwu}, is really excluded therefore depends on the unpolarized $\Lambda$ fragmentation
functions.
Present fits differ in flavor structure, and the $\Lambda$ yield at RHIC at low $p_T$ is not yet well described. A reliable extraction of the polarized fragmentation needs a stable baseline for $\Delta s$ and the unpolarized fragmentation, or a joint fit of both with the polarized fragmentation functions. To further explore what information the STAR data may provide once the unpolarized fragmentation is under control, we concentrate on fragmentation of the DSV type in the following.

\subsection{Sensitivity to the strange-quark helicity}\label{sec:ds}

In DSV scenarios~1 and~2 the $\Lambda$ spin is carried mostly by strange quarks, and $\DLL$ is then sensitive to the strange-quark helicity $\Delta s+\Delta\bar s$ of the polarized proton.
Since the polarized cross section is linear in $\Delta s+\Delta\bar s$, its contribution can be split into bins of $x$.
Weighting each STAR data point at $0<\eta<1.2$ with its sensitivity to $\Delta s$, about 90\% (75\%) comes from $0.05<x<0.3$ for the shape of DSSV14 (NNPDFpol2.0) and most of the rest from $0.02<x<0.05$, the latter mainly through the data points at the lowest $p_T$.
In this $x$ range the presently available sets of helicity parton distributions differ even in the sign of $\Delta s$.
It is positive in DSSV14, whose $\Delta s$ is constrained by kaon production in SIDIS, close to zero in BDSSV24, and negative in NNPDFpol2.0, which is based on inclusive data and SU(3) symmetry.
This is the long-standing tension between the negative first moment of $\Delta s+\Delta\bar s$ from inclusive data and the small or positive $\Delta s$ seen in SIDIS~\cite{Leader:2010rb,Aidala:2012mv,Ethier:2017zbq,Ji:2020ena}.
It causes the spread of the curves for scenarios~1 and~2 in the upper row of Fig.~\ref{fig:main}. With $\Delta s=\Delta\bar s=0$ the three sets give nearly the same $\DLL$.

\begin{figure}[tb]
\includegraphics[width=\columnwidth]{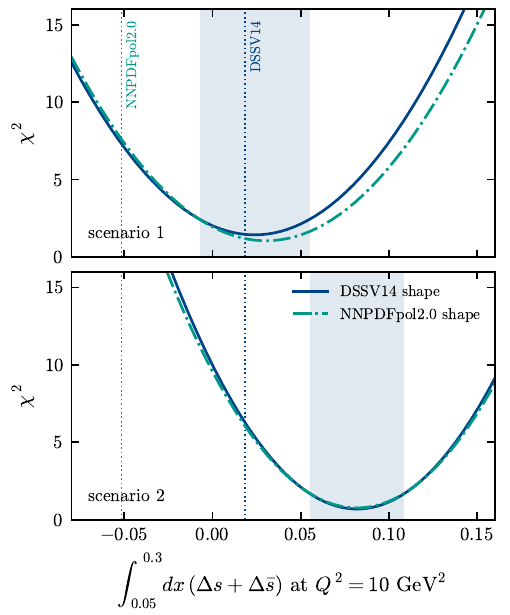}
\caption{$\chi^2$ of the STAR data ($\Lambda+\Lb$, $0<\eta<1.2$) in scenarios~1 and~2 versus the truncated moment of $\Delta s+\Delta\bar s$, which is varied by multiplying $\Delta s+\Delta\bar s$ of DSSV14 (blue solid) or NNPDFpol2.0 (teal dash-dotted) by a constant factor, with all other distributions fixed. NLO, DSV fragmentation functions. Dotted lines: unscaled values; shaded: $\Delta\chi^2\le1$ for DSSV14.}
\label{fig:ds}
\end{figure}

To quantify the constraint, we multiply $\Delta s+\Delta\bar s$ of a given set by a constant factor, keeping its shape in $x$ and all other parton distributions fixed, and compute the $\chi^2$ as a function of the truncated moment $\int_{0.05}^{0.3}dx\,(\Delta s+\Delta\bar s)$ at $Q^2=10$~GeV$^2$, whose interval covers most of the sensitivity (Fig.~\ref{fig:ds}).
In scenario~1 the data give $0.024\pm0.031$ for the shape of DSSV14 and nearly the same for that of NNPDFpol2.0, so for these two the result depends little on the shape.
The unscaled value of DSSV14, $+0.018$, is compatible with the data, and so is a vanishing moment ($\Delta\chi^2<1$). The value of NNPDFpol2.0, $-0.052$, is disfavored by $\Delta\chi^2=6.6$. This constraint comes mainly from the
STAR data at $p_T< 4$~GeV. Without the lowest point, at $p_T=1.5$~GeV, the value of NNPDFpol2.0 is disfavored by $\Delta\chi^2=3.7$, and the three points above 4~GeV alone do not discriminate.
Scenario~2 prefers a larger moment and disfavors both sets.

The strength of this constraint depends on fragmentation since the data constrain the product $\Delta s\times\Delta D_s^\Lambda$.
If $\Delta D_s^\Lambda$ is scaled by a factor 1/2 (2), the value of NNPDFpol2.0 is disfavored by $\Delta\chi^2=3.9$ (14).
A factor 1/2 also results if half of the $\Lambda$ hyperons were produced without spin transfer (Sec.~\ref{sec:results}).
With MAPFF1.0, where a larger fraction of the $\Lambda$ hyperons comes from strange quarks than in DSV, NNPDFpol2.0 again gives clearly the largest $\chi^2$ in scenarios~1 and~2 (Table~\ref{tab:chi2}). With AKK08 and NPC23, where most $\Lambda$ hyperons come from gluons, $\DLL$ is less sensitive to $\Delta s$, and the data discriminate less between the helicity distributions.
A $\Delta s$ at $x\approx0.05$--0.3 as negative as in NNPDFpol2.0 is thus disfavored if strange quarks fragment into $\Lambda$ hyperons as strongly as in DSV or MAPFF1.0. In an LO analysis of the 2009 STAR data, Liu and Ma~\cite{Liu:2019xcf} found a small negative first moment, $\Delta s\approx-0.025\pm0.019$. Since the data probe only part of the $x$ range, this need not contradict our result for the truncated moment. The STAR data are therefore sensitive to $\Delta s$ where inclusive and semi-inclusive analyses disagree, through $\Lambda$ instead of kaon fragmentation, and could enter global analyses
once the $\Lambda$ fragmentation functions are known better.
Conversely, scenarios~1 and~2 can be tested only in an analysis that also involves $\Delta s$.

\subsection{Predictions at $\sqrt{s}=510$~GeV}\label{sec:510}

\begin{figure}[tb]
\includegraphics[width=\columnwidth]{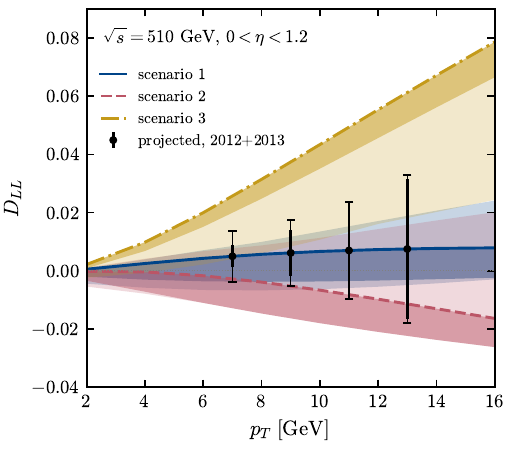}
\caption{$\DLL$ for $\vec p\,p\to(\vec\Lambda+\vec{\Lb})X$ at $\sqrt{s}=510$~GeV and $0<\eta<1.2$ at NLO for the three DSV scenarios. Lines: DSSV14 with DSV, blue solid for scenario~1,
red dashed for scenario~2, and yellow dash-dotted for scenario~3; dark bands: envelopes of the results for DSSV14, BDSSV24, and NNPDFpol2.0 with the DSV fragmentation functions; light bands: envelopes in addition using the MAPFF1.0, AKK08, and NPC23 fragmentation functions. Error bars: estimated uncertainties of the STAR data from 2012 and 2013 (332~pb$^{-1}$ versus 71~pb$^{-1}$ at 200~GeV), statistical only (thick) and with a systematic uncertainty of 0.008 (thin), plotted on the curve for scenario~1.}
\label{fig:510}
\end{figure}

STAR has also recorded longitudinally polarized collisions at $\sqrt{s}=510$~GeV~\cite{STAR:2019yqm,STAR:2021mqa}, whose analysis in terms of $\DLL$
is ongoing~\cite{Zhang:2026lam}. Figure~\ref{fig:510} shows our predictions at this energy. We also present rough estimates of the expected statistical uncertainties,
obtained by scaling the ones of the 200~GeV data with the recorded luminosity and with our cross sections, assuming the same efficiencies and triggers.
The dark bands in Fig.~\ref{fig:510} show the spread obtained for the three sets of helicity distributions with the DSV fragmentation functions, while the light bands, as a reminder, present the variation of results for
all four sets of fragmentation functions. The data reach higher $p_T$, and at a given $p_T$ they probe the polarized proton at values of momentum fraction $x$ about 2.5 times smaller
than at 200~GeV. Suppose that scenario~1 is realized, as preferred by the 200~GeV data. Then, for DSSV14 and the DSV fragmentation functions, the combined 200 and 510~GeV data would disfavor scenario~2 by about three standard deviations, depending on the systematic uncertainty, and clearly exclude scenario~3. With the other fragmentation functions scenario~3 lies much closer to scenario~1, and the light bands for all three scenarios overlap (Fig.~\ref{fig:510}). Scenario~3 then still gives the largest $\DLL$, but its difference from scenario~1 is only about as large as the projected uncertainty in a single bin, and the 510~GeV data alone could
likely
not exclude it. The dark bands, however, cover only the $\Delta s$ of the three present sets. A larger $\Delta s$ than in any of them could make scenario~2 look like scenario~1 (see Sec.~\ref{sec:scan} below).

\begin{figure}[tb]
\includegraphics[width=0.92\columnwidth]{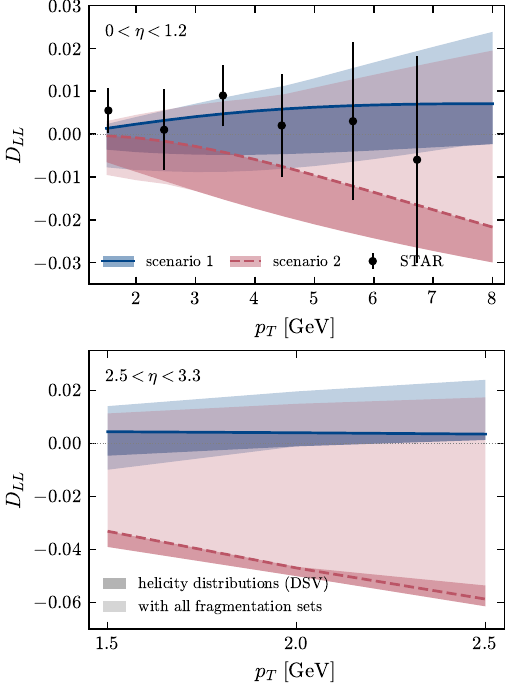}
\caption{$\DLL$ for $\vec p\,p\to(\vec\Lambda+\vec{\Lb})X$ at $\sqrt{s}=200$~GeV in scenarios~1 (blue) and~2 (red) at NLO, at $0<\eta<1.2$ with the STAR data~\cite{STAR:2023hwu} (upper panel) and at $2.5<\eta<3.3$ (lower panel). Dark bands: envelopes of the results for DSSV14, BDSSV24, and NNPDFpol2.0 with the DSV fragmentation functions; light bands: envelopes in addition using the MAPFF1.0, AKK08, and NPC23 fragmentation functions; lines: DSSV14 with DSV, solid for scenario~1 and dashed for scenario~2.}
\label{fig:fwd}
\end{figure}

\subsection{Opportunities at forward rapidities}\label{sec:fwd}

At forward rapidities the polarized proton is probed at larger $x$, where its polarization is predominantly carried by the $u$ and $d$ valence quarks and $\Delta s$ plays a minor role. $\DLL$ is then sensitive to the polarization transferred from $u$ and $d$ quarks, which distinguishes scenarios~1 and~2. Figure~\ref{fig:fwd} compares the results for the two scenarios at central rapidity and at $2.5<\eta<3.3$. As before, the dark bands show the spread
obtained from using the three sets of helicity distributions along with the DSV fragmentation functions, the light bands all combinations with the four sets of fragmentation functions. At central rapidity even the dark bands overlap at low $p_T$, since the differences in $\Delta s$ for the various helicity distributions are as large as the differences among the fragmentation scenarios, and the light bands overlap everywhere. In contrast to this,
at forward rapidity $\Delta s$ hardly matters. At $p_T=2.5$~GeV, setting $\Delta s=\Delta\bar s=0$ changes $\DLL$ by at most 0.005, for all sets, and the dark bands are clearly separated. The difference
in $\DLL$ between the two scenarios, on the other hand, depends on how strongly $u$ and $d$ quarks fragment into $\Lambda$ hyperons in the unpolarized case. At $p_T=2.5$~GeV, the difference is
about 0.055 with DSV, 0.025 with MAPFF1.0, 0.012 with AKK08 and only 0.005 with NPC23, so that the light bands overlap also at forward rapidity. For fragmentation of the DSV type, a forward measurement would thus determine the polarization transfer from $u$ and $d$ quarks to the $\Lambda$ nearly independently of $\Delta s$, and the central data would then constrain $\Delta s$ as described in Sec.~\ref{sec:ds}.
We do not go beyond $\eta=3.3$, since closer to $\eta=4$ all present helicity distributions violate the positivity bound $|\Delta q|\le q$ for $x\gtrsim0.7$.

Similar information
is accessible in semi-inclusive deep-inelastic scattering with a polarized lepton, where $u$ quarks dominate through their charge~\cite{HERMES:2006lro,COMPASS:2009nhs,CLAS:2025jxb}, and could be obtained with much higher precision at the Electron-Ion Collider~\cite{AbdulKhalek:2021gbh}.

\subsection{Separating $\Delta s$ from
polarized fragmentation}\label{sec:scan}

\begin{figure}[tb]
\includegraphics[width=\columnwidth]{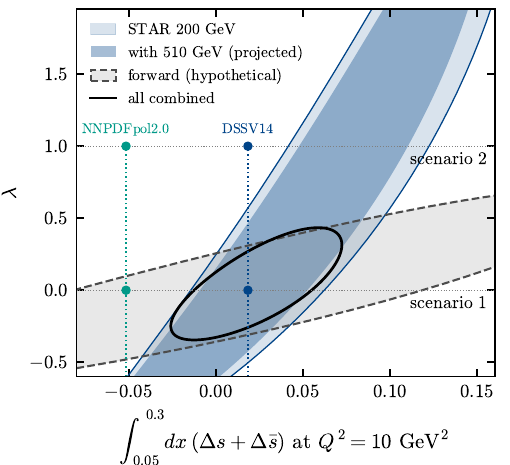}
\caption{Separation of $\Delta s$ and the polarized fragmentation
functions
by central and forward data. Horizontal axis:
truncated
moment of the strange-quark helicity, varied with the shape of DSSV14; vertical axis: polarized fragmentation, from scenario~1 ($\lambda=0$) to scenario~2 ($\lambda=1$). Regions allowed at one standard deviation by the STAR data at 200~GeV (light blue), together with the projected 510~GeV data of Fig.~\ref{fig:510} (dark blue), by a hypothetical forward measurement (grey), and by all of them (black line). The projected and hypothetical data are assumed to follow DSSV14
and DSV scenario~1. Values of $\lambda$ below 0 or above 1 extrapolate beyond the two scenarios.
Dots on dotted lines:
DSSV14 and NNPDFpol2.0 in the two scenarios.}
\label{fig:scan}
\end{figure}

The comparisons of scenarios~1 and~2 at 200 and 510~GeV shown above hold only for fixed $\Delta s$. In scenario~2 the $u$ and $d$ quarks transfer a negative polarization to the $\Lambda$, which can be compensated by  a larger $\Delta s$.
The central-rapidity data therefore constrain only a combination of $\Delta s$ and the polarized fragmentation functions. This is further explored in Fig.~\ref{fig:scan}, where we vary the moment of $\Delta s+\Delta\bar s$
as in Sec.~\ref{sec:ds}, and the polarized fragmentation functions of all partons $c$ as
\begin{equation}
\Delta D_c^{\Lambda,(\lambda)}=(1-\lambda)\,\Delta D_c^{\Lambda,(1)}+\lambda\,\Delta D_c^{\Lambda,(2)}\,.
\label{eq:lambda}
\end{equation}
Here the superscripts (1) and (2) denote the DSV scenarios, so that $\lambda=0$ gives scenario~1 and $\lambda=1$ scenario~2. Values outside this range extrapolate beyond the two scenarios. For $\lambda>1.4$ the polarized strange-quark fragmentation function would exceed the unpolarized one at large $z$. All other inputs are kept fixed: DSSV14 for the other helicity PDFs, CT18, and the unpolarized DSV fragmentation functions, at NLO,
as well as $\mu=2p_T$. We compute $\chi^2$ with the uncertainties of each data point added in quadrature and without correlations among the points.
We include projected data at 510~GeV following Sec.~\ref{sec:510} (Fig.~\ref{fig:510}), as well as hypothetical forward data (see previous section) that are assumed to follow the prediction for
DSSV14
and  DSV
scenario~1. The projected and hypothetical data points are thus centered on this prediction.
The regions shown are those where $\chi^2$ lies less than 2.30 above its minimum, which for two parameters
corresponds to one standard deviation. The 200~GeV data allow a diagonal band. Scenario~2 describes them as well as scenario~1 if the moment of $\Delta s$ is about 0.08 instead of 0.02. The 510~GeV data narrow this band but do not change its direction, so that with $\Delta s$ a free parameter they cannot tell the two scenarios apart.

At forward rapidities $\DLL$ depends mainly on $\lambda$ (Sec.~\ref{sec:fwd}), and a measurement there would select a nearly horizontal band that crosses the central one. Figure~\ref{fig:scan} shows this for a hypothetical measurement at $2.5<\eta<3.3$, with two points at $p_T=1.5$ and 2.5~GeV and
assuming
twice the uncertainties of the
central-rapidity
STAR data at the same $p_T$. Together with the central data, such a measurement would disfavor scenario~2 even with $\Delta s$ free. The smallest $\chi^2$ at $\lambda=1$, for any moment of $\Delta s$, lies 14 units above the overall minimum, which corresponds to almost four standard deviations. With three times the central uncertainties instead of
two times,
this drops to 2.5 standard deviations.
It also needs to be kept in mind that
at these low $p_T$ our leading-power calculation is less certain.
Our estimates
should therefore not be taken too literally.
However, the {\it direction} of the forward band does not depend on these assumptions. Since this band crosses the central one, it
could potentially resolve
the ambiguity presented
by possible trade-offs between $\Delta s$ and $\lambda$. How well this allows one to separate the scenarios
also
depends on how strongly $u$ and $d$ quarks fragment into $\Lambda$ hyperons (Sec.~\ref{sec:fwd}).

Figure~\ref{fig:scan} is only a two-parameter slice. A joint fit would also vary the shape of $\Delta s$, the unpolarized fragmentation functions, and the flavor dependence of the polarized ones.

\section{Conclusions}
\label{sec:conc}

We have presented the NLO QCD corrections to the partonic cross sections for longitudinal spin transfer in hadronic collisions, for all channels. They were obtained by three calculations, whose results
agree: a traditional analytical one, one with the FeynFacet framework, and one based on crossing of
cross sections for two longitudinally polarized incoming partons.
For $\DLL$ in $\vec p\,p\to\vec\Lambda X$ at RHIC the corrections to the cross sections are large. They cancel to some extent but still lower $|\DLL|$ by up to 35\%. They also reduce the scale dependence of the cross sections by factors of 1.6 to 2. A major uncertainty is
presented by the unpolarized $\Lambda$ fragmentation functions. With the DSV set, the STAR data exclude flavor-independent polarized fragmentation (scenario~3 of DSV). In the more recent unpolarized fragmentation functions, MAPFF1.0, AKK08, and NPC23,
$u$ and $d$ quarks are much less likely to fragment into $\Lambda$ hyperons,
and gluons dominate. Scenario~3 is then also compatible with the data. Moreover, none of the four sets describes the $\Lambda$ yield at RHIC at the relevant $p_T$ well. Firm statements on the polarized fragmentation
functions
therefore need a stable baseline for the unpolarized fragmentation functions.

For fragmentation of the DSV type, $\DLL$ also strongly depends on the proton's strange-quark helicity parton distribution.
At $x\approx0.05$--0.3 the data then disfavor a $\Delta s$ as negative as the one in NNPDFpol2.0, mainly through the points at low $p_T$.
For given helicity distributions and fragmentation functions, the data at 200~GeV and the forthcoming data at 510~GeV would, in combination,
distinguish scenarios~1 and~2 at about three standard deviations. If one, however, takes the viewpoint that $\Delta s$ is currently only
poorly known, the data constrain only a combination of $\Delta s$ and the polarization transfer from $u$ and $d$ quarks (Fig.~\ref{fig:scan}). Measurements at forward rapidities, or of $\Lambda$ production in polarized lepton-nucleon scattering, for example at the Electron-Ion Collider,
might
determine this transfer nearly independently of $\Delta s$.

The currently available polarized $\Lambda$ fragmentation functions, which date from 1998, should be revisited once a stable baseline for $\Delta s$ and unpolarized $\Lambda$
fragmentation is available, ideally in a joint fit that includes the spin-transfer data from RHIC at 200 and 510~GeV and SIDIS data on $\Lambda$ spin transfer.
We expect our full NLO calculation for $\vec{p}p\to \vec{\Lambda}X$ presented in this paper to become a valuable resource for such an analysis.

\begin{acknowledgments}
We are grateful to Patrick Tollkühn for collaboration at an early stage of this work in the context of~\cite{Tollkuhnmaster}.
We thank Ernst Sichtermann and Qinghua Xu for helpful information and encouragement,
and Ignacio Borsa and Ramiro Martinez for useful discussions.
Claude (Anthropic) Opus 5.5 was used for operating FeynFacet, writing analysis scripts for Sec.~\ref{sec:Pheno}, performing literature research, as well as drafting and editing the manuscript.
GPT-6.1-Sol (OpenAI) was used for feedback on successive manuscript drafts.
The authors take full responsibility for the content of the paper. This work
has been supported by Deutsche Forschungsgemeinschaft (DFG) through the
Research Unit FOR 2926 (Project No. 409651613), and by the National Science Foundation under Grant No.~PHY-2515057.
\end{acknowledgments}

\bibliography{refs}

\end{document}